\documentclass[aip,jcp,amsmath,amssymb,preprint,tightenlines,11pt,groupedaddress,showkeys,notitlepage,floatfix,nofootinbib]{revtex4-2}
\usepackage[T1]{fontenc}
\usepackage[utf8]{inputenc}
\usepackage{lmodern,graphicx,booktabs,placeins,microtype}
\usepackage[unicode,hidelinks]{hyperref}
\hypersetup{pdfcreator={},pdfproducer={},pdftitle={Long-time self-diffusion in free-draining Brownian hard spheres to second order in volume fraction},pdfauthor={Zijian Liu, Julian Olszewski, Jie Xu}}
\setcitestyle{numbers,square}
\ifdefined\pdfinfoomitdate\pdfinfoomitdate=1\fi
\ifdefined\pdftrailerid\pdftrailerid{}\fi
\ifdefined\pdfsuppressptexinfo\pdfsuppressptexinfo=15\fi
\begin{document}
\title{Long-time self-diffusion in free-draining Brownian hard spheres\\ to second order in volume fraction}
\author{Zijian Liu}
\thanks{These authors contributed equally.}
\author{Julian Olszewski}
\thanks{These authors contributed equally.}
\author{Jie Xu}
\email{jiexu@uic.edu}
\affiliation{Department of Mechanical and Industrial Engineering, University of Illinois Chicago, Chicago, Illinois 60607, USA}
\begin{abstract}
How does a second neighbor change the long-time self-diffusion of a
Brownian hard sphere? For identical spheres without hydrodynamic
interactions, we calculate the quadratic term in the volume-fraction
expansion. Closing the pair equation with a superposition of two
isolated pair responses gives a coefficient of 2.8294. This
approximation leaves a nonzero probability current normal to the contact
surfaces. Restoring zero normal current at all three contacts lowers the
coefficient by an amount proportional to the diffusive dissipation of
the correction. Numerical evaluation of two variational bounds places
the coefficient of the weak problem between 1.2300 and 1.2301, about
57\% below the pair prediction. Its identification with the physical
coefficient requires a finite-energy remainder and a dilute expansion
compatible with linear response. A prespecified analysis of equilibrium
Brownian dynamics simulations gives \(1.19\pm0.08\), including
statistical and systematic uncertainties. The simulations resolve the
reduction from pair superposition but cannot distinguish the calculated
coefficient from a cubic fit over the fluid range.
\end{abstract}
\maketitle

\section*{1. Introduction}\label{introduction}

A sphere in a dilute suspension can encounter the same neighbor
repeatedly before the two diffuse apart. For identical Brownian hard
spheres without hydrodynamic interactions, pair encounters alone give
the initial slope~\cite{r1,r2}. At a volume fraction of 0.01, the linear
term lowers the self-diffusivity by 2\% of its free value. The quadratic
term is the first to depend on two neighbors at once. Its sign
determines whether the initial slope overestimates or underestimates the
loss of diffusivity.

We calculate this term by asking how a tagged sphere drifts under a weak
constant force. The Einstein relation connects its linear mobility to
its equilibrium self-diffusivity~\cite{r3}. The driving protocol matters
in microrheology~\cite{r4}. A trapped probe in an active suspension, for
example, can approach either constant-force or constant-velocity
conditions~\cite{r5}. Even in a dilute passive bath, the approach to
steady drift at finite force differs from that in linear response~\cite{r6}. Here the force serves only to calculate the linear response.
The simulations measure spontaneous motion at equilibrium.

Two choices isolate the effect of hard contacts. First, the particles
diffuse independently between collisions. Hydrodynamic interactions
change even the linear coefficient, from \(-2\) to about \(-2.10\) for
no-slip spheres~\cite{r7}. In simulations of nearly hard spheres,
including far-field hydrodynamic interactions increased the long-time
self-diffusivity relative to free-draining dynamics~\cite{r8}. Second,
tagging a sphere leaves its radius and free diffusivity unchanged.
Varying the probe size would also change the region from which its
neighbors are excluded~\cite{r9,r10}.

Existing approximations disagree even on the sign of the curvature. The
friction approximation of Szamel and Leegwater~\cite{r11} gives a
quadratic coefficient of \(7/3\) on expanding their Eqs. (16) and (17).
The contact approximation in Eq.~(47) of Ref.~\cite{r12} gives \(-1\).
Brownian dynamics (BD) probes the response at finite concentration~\cite{r13}, where higher powers of volume fraction also contribute. Riest
et al.~\cite{r14} fitted a cubic up to a volume fraction of 0.494 with the
linear term fixed. Their quadratic parameter was 1.272 {[}their Eq.~(47){]}. Brady's contact approximation~\cite{r15} also gives \(-1\) on
expanding Eqs. (48) and (49) of Ref.~\cite{r14}.

To separate the effect of two independent encounters from that of the
three contact constraints, we start with Kirkwood's superposition
approximation~\cite{r16}. It replaces the equilibrium triplet distribution
by a product of pair distributions. Experiments have tested this product
in quasi-two-dimensional colloids~\cite{r17}. We linearize the product for
a weakly driven sphere and calculate the change required to prevent
probability from flowing through each hard contact.

Brownian viscosity~\cite{r18} probes a quadrupolar response to shear. This
response is even under inversion of all relative positions and has zero
projection onto the drift of a tagged particle. A force on one sphere
excites a dipole. When one neighbor is far away, the response of the
remaining pair supplies a boundary term in the drift. The three contact
conditions remove more than half the quadratic contribution predicted by
pair superposition.

\section*{2. Self-diffusion and linear
response}\label{self-diffusion-and-linear-response}

\subsection*{2.1 A tagged sphere at
equilibrium}\label{a-tagged-sphere-at-equilibrium}

Consider \(N+1\) identical spheres of radius \(a\) and free diffusivity
\(D_0\). We label one sphere 0 and refer to the remaining spheres as the
bath. In a periodic box the equilibrium distribution is uniform over
configurations without overlaps. With length in units of \(a\) and time
in units of \(a^2/D_0\), the dimensionless number density \(n\) gives
the volume fraction \(\phi=4\pi n/3\) in the thermodynamic limit.

Let \(\Delta x_0(t)\) be the unwrapped displacement of the tagged sphere
at equilibrium. Its mean-square displacement gives
\(D_L^s/D_0=\lim_{t\to\infty}\langle|\Delta x_0(t)|^2\rangle_{\rm eq}/(6t)\).
We seek the coefficient \(d_2\) in the dilute expansion
\[\frac{D_L^s}{D_0} = 1 - 2\phi + d_2\phi^2 + o(\phi^2).\tag{1}\] A
positive \(d_2\) places the diffusivity above the linear prediction at
low concentration. The initial slope remains negative.

\subsection*{2.2 Response to a weak
force}\label{response-to-a-weak-force}

To calculate the same coefficient, apply a force
\(\mathbf F=k_BT\epsilon\mathbf e/a\) only to sphere 0, where
\(\mathbf e\) is a unit vector {[}Fig.~1(a){]}. An isolated sphere
drifts at dimensionless speed \(U_0=\epsilon\). If \(U\) is the steady
drift along the force, the Einstein relation gives
\(D_L^s/D_0=\lim_{\epsilon\to0}U/U_0\)~\cite{r3}. We take the
thermodynamic limit first. The hierarchy below expands the drift in
density before taking linear response. We require the same quadratic
term when the order of these two operations is reversed.

Write \(X=(x_0,\ldots,x_N)\) and let \(\Omega\) denote the
configurations with all separations at least 2. The linear response
\(\Psi\) of the steady density
\(P=P_{\rm eq}[1+\epsilon\Psi+o(\epsilon)]\) satisfies
\[\sum_{i=0}^N \Delta_i \Psi = 0 \ \ \text{in }\Omega,\qquad (\nabla_i - \nabla_j)\Psi\cdot\mathbf n_{ij} = b_{ij} \ \ \text{on }|x_i - x_j| = 2.\tag{2}\]
Here \(\mathbf n_{ij}=(x_i-x_j)/|x_i-x_j|\) points toward sphere \(i\).
The imposed flux is \(b_{0j}=\mathbf e\cdot\mathbf n_{0j}\) on tracer
contacts and zero on bath contacts. The contact force changes the drift
according to
\[\lim_{\epsilon\to0}\frac{U}{U_0}=1+\sum_{j=1}^N\left\langle\delta(|x_0-x_j|-2)\,(\mathbf e\cdot\mathbf n_{0j})\,\Psi\right\rangle_{\rm eq}.\tag{3}\]
The delta denotes the one-sided surface measure from the allowed region.
The equilibrium term independent of \(\Psi\) vanishes by symmetry.

For a single bath sphere at relative position \(\mathbf r = x_1 - x_0\),
Eq.~(2) gives \(\Delta\psi = 0\) outside the exclusion sphere of radius
2 with \(2\partial_r\psi = -\mathbf e\cdot\hat{\mathbf r}\) at contact.
Its decaying dipole solution is
\[\psi(\mathbf z) = \frac{2\,\mathbf e\cdot\mathbf z}{|\mathbf z|^3},\qquad \psi\big|_{|\mathbf z|=2} = \tfrac12\,\mathbf e\cdot\hat{\mathbf z},\tag{4}\]
which gives the linear coefficient \(-2\) in Eq.~(1)~\cite{r1,r3}.

\begin{figure}[!htbp]
\centering
\includegraphics[width=0.96\linewidth]{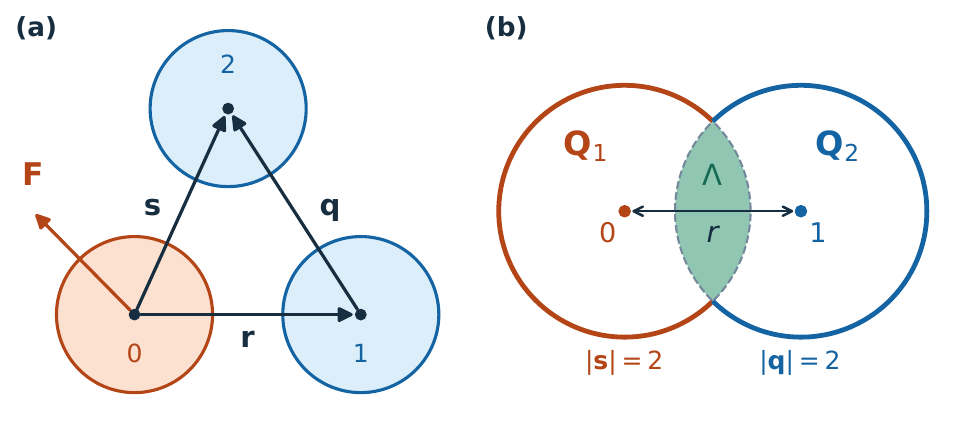}
\caption{Contact geometry in units of the sphere radius. (a) A weak
force acts on the tagged sphere 0. All three spheres diffuse freely
between contacts. (b) For \(2<r<4\), the shaded lens is the overlap of
the two excluded volumes. The exposed arcs give the two contact
integrals for the center of sphere 2.}
\end{figure}

\subsection*{2.3 Measuring the quadratic
coefficient}\label{measuring-the-quadratic-coefficient}

In equilibrium simulations every sphere can serve as the tagged
particle. We measure the growth rate of the equilibrium mean-square
displacement~\cite{r19} and subtract the known pair contribution. In the
long-time, zero-step limit the resulting quantity is
\(z_0(\phi)=(D_L^s/D_0-1+2\phi)/\phi^2\). Its intercept at zero volume
fraction is \(d_2\). Halving the volume fraction reduces the quadratic
signal by a factor of four.

A two-particle propagator provides a benchmark for hard-sphere dynamics~\cite{r20}. We calculated one for the discrete reflection rule used here.
At each lag and step we subtract the predicted diffusivity through first
order in concentration before dividing by \(\phi^2\). The resulting
remainder \(Y_w\) still depends on the observation window \(w\) {[}Fig.~2(a){]}. The negative \(t^{-5/2}\) tail of the velocity correlation in
hard-sphere BD~\cite{r21} gives a positive \(t^{-3/2}\) contribution to
the approach of the diffusivity to its limit. Pair subtraction removes
its leading dilute part. We fit the remaining amplitude over the
observed windows together with the step dependence.

The equilibrium estimate in Fig.~2(b) lies well below the pair
prediction. Its combined uncertainty spans the entire variational
interval. The fluid-range fit of 1.272~\cite{r14} lies 1.04 combined
uncertainties above the estimate. We define the weak problem in Sec.~5
and describe the model average in Sec.~7.2.

\begin{figure}[!htbp]
\centering
\includegraphics[width=0.96\linewidth]{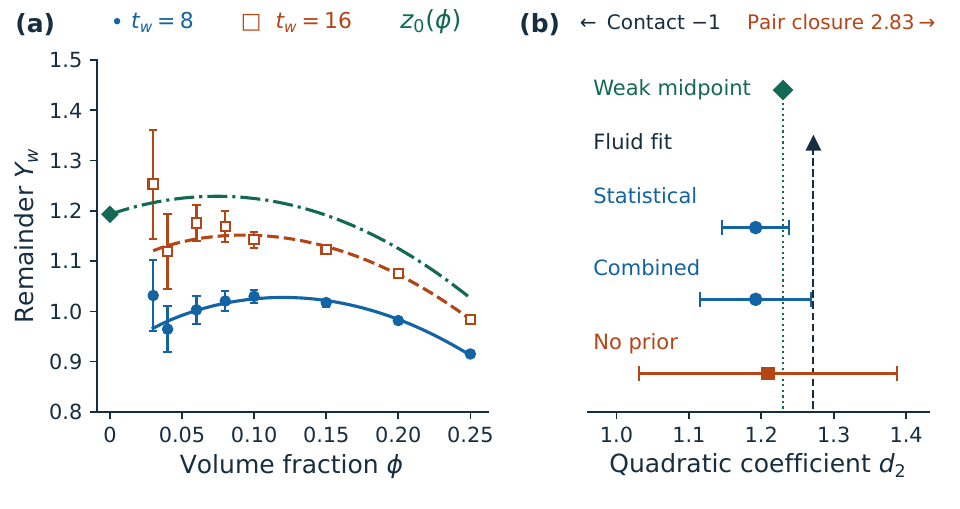}
\caption{Equilibrium estimate of the quadratic coefficient. (a) Symbols
give \(Y_w\) at step 0.002 with one statistical standard error. Solid
and dashed lines give the fits for windows starting at \(t_w=8\) and 16.
The dash-dotted curve shows the polynomial part \(z_0(\phi)\) of the
highest-weight fit after removal of the step, tail and residual pair
terms. The diamond marks its intercept. (b) Blue bars show the
statistical and combined uncertainties of the model average. The bottom
bar gives the combined uncertainty in a post hoc fit without the
calibration prior. Vertical lines mark the variational midpoint and the
fit of Ref.~\cite{r14}. Arrows identify predictions outside the plotted
range.}
\end{figure}

\FloatBarrier

\section*{3. Reduction to contact
integrals}\label{reduction-to-contact-integrals}

\subsection*{3.1 The pair equation of the
hierarchy}\label{the-pair-equation-of-the-hierarchy}

Let \(g(\mathbf r)\) and \(g_3(\mathbf r,\mathbf s)\) be the one- and
two-particle densities conditional on the tracer, divided by \(n\) and
\(n^2\), respectively. Here \(\mathbf r=x_1-x_0\),
\(\mathbf s=x_2-x_0\), and \(\mathbf q=\mathbf s-\mathbf r\). At second
order in density we need only the dilute limit of \(g_3\). We identify
it with the isolated triplet under the conditions stated below.

Integrating over the third sphere introduces two moving boundaries
{[}Fig.~1(b){]}. Zero relative flux on each boundary leaves a
divergence-free field \(\mathbf j\). The physical relative current is
\(-\mathbf j\). \[\begin{aligned}
 \nabla_{\mathbf r}\cdot\mathbf j&=0\quad(r>2),\qquad
 \hat{\mathbf r}\cdot\mathbf j=0\quad(r=2),\\
 \mathbf j&=2\nabla_{\mathbf r}g+\epsilon\mathbf e\,g+n(\mathbf Q_2-\mathbf Q_1),\\
 \mathbf Q_1&=\oint_{s=2,\,q\ge2}g_3\hat{\mathbf s}\,dS_s,\qquad
 \mathbf Q_2=\oint_{q=2,\,s\ge2}g_3\hat{\mathbf q}\,dS_q.
\end{aligned}\tag{5}\] At equilibrium the dilute triplet density is
unity on allowed configurations. The two exclusion spheres overlap for
separations below four radii. Their overlap volume
\(\Lambda=\pi(8+r)(4-r)_+^2/12\) gives the pair density
\(g=1+n\Lambda+O(n^2)\). For \(2\le r\le4\) the two surfaces contribute
\(8\pi n(1-r^2/16)\hat{\mathbf r}\) to \(\mathbf j\) at first order,
exactly cancelling \(2n\nabla\Lambda\). Both terms vanish beyond the
overlap region. Under forcing the far-field value of \(\mathbf j\) is
\(\epsilon\mathbf e(1-2\phi)\) to first order in both force and
concentration.

Write \(\Psi_3\) for the coefficient of \(\epsilon\) in the dilute
triplet density. In the pair density, the corresponding coefficient is
\([H_0(r)+nH_1(r)]\mathbf e\cdot\hat{\mathbf r}\) to first order in
\(n\), with \(H_0=2/r^2\). By Eq.~(3) the contact correction to the
drift is \(-(16\pi/3)n[H_0(2)+nH_1(2)]\) through order \(n^2\). Thus
\(d_2=-3H_1(2)/\pi\).

\subsection*{\texorpdfstring{3.2 The \(l=1\) radial problem and Green
identity}{3.2 The l=1 radial problem and Green identity}}\label{the-l1-radial-problem-and-green-identity}

Define \(\mathbf Q_i^{(1)}\) as the linear response of the dilute
contact integrals. Resolve their difference
\(\mathbf Q'=\mathbf Q_2^{(1)}-\mathbf Q_1^{(1)}\) along and
perpendicular to the separation.
\[\mathbf Q'=K_\parallel(\mathbf e\cdot\hat{\mathbf r})\hat{\mathbf r}+K_\perp[\mathbf e-(\mathbf e\cdot\hat{\mathbf r})\hat{\mathbf r}].\tag{6}\]
With \(g_1=\Lambda\), projection of Eq.~(5) onto the dipole at order
\(n\epsilon\) gives \[\begin{aligned}
H_1''+\frac2rH_1'-\frac2{r^2}H_1&=-\frac12 F_1,\qquad F_1=g_1'+K_\parallel'+\frac2r(K_\parallel-K_\perp),\\
2H_1'(2)&=-g_1(2)-K_\parallel(2).
\end{aligned}\tag{7}\] Apply the radial Green identity with weight
\(r^2\) and decaying solution \(r^{-2}\). The left side integrates to
\([H_1'+2H_1/r]_2^\infty\), with zero outer term for a decaying
response. Thus \(2H_1(2)=g_1(2)+K_\parallel(2)+\int_2^\infty F_1\,dr\).
The lower limits of the two derivative terms in \(F_1\) cancel the
contact values. For a remote neighbor we use the isolated contact
response, which gives \(\mathbf Q_1^{(1)}\to(8\pi/3)\mathbf e\) and
\(\mathbf Q_2^{(1)}\to0\). The far-field value
\(K_\parallel(\infty)=K_\perp(\infty)=-8\pi/3\) supplies the constant in
\[\begin{aligned}
d_2&=4-\frac{3}{\pi}\int_2^\infty\frac{K_\parallel-K_\perp}{r}\,dr=4+\frac{9}{8\pi^2}J,\\
J&=\int_{r>2}\nabla u(\mathbf r)\cdot\mathbf Q'(\mathbf r)\,d^3r,\qquad u(\mathbf r)=\frac{\mathbf e\cdot\mathbf r}{r^3}.
\end{aligned}\tag{8}\] The order of integration matters. At fixed force
direction the constant part of \(\mathbf Q'\) multiplies a kernel of
order \(r^{-3}\) in three dimensions. The integral of its absolute value
grows logarithmically. Integrating over each spherical shell first
cancels that part, since \(I-3\hat{\mathbf r}\hat{\mathbf r}\) has zero
angular mean. This angular cancellation removes only the constant part
of the contact response. The difference \(K_\parallel-K_\perp\) remains
in the radial integral. Averaging over the force direction is equivalent
on spherical shells. An ellipsoidal cutoff at fixed force direction
would retain a shape-dependent term (supplementary material, Sec. S1.1).

\section*{4. What pair superposition
predicts}\label{what-pair-superposition-predicts}

We close Eq.~(5) by approximating the triplet density in its two contact
integrals. On allowed configurations the unforced bath pair contributes
unity to the Kirkwood product. Linearizing the two factors involving the
tagged sphere gives \(\psi^K=\psi(\mathbf r)+\psi(\mathbf s)\). We
denote the contributions from the two contact surfaces by \(J_1\) and
\(J_2\), with \(J^K=J_2-J_1\). Integrating separately over overlapping
and separated exclusion spheres gives \(J^K=2\pi^2(12\ln2-13)/9\)
(supplementary material, Sec. S1.1). Thus Eq.~(8) gives
\[d_2^K = \frac{3}{4} + 3\ln 2 \simeq 2.82944.\tag{9}\] The far-field
contribution of 4 outweighs the negative contribution from the contact
integrals. Superposition thus predicts a smaller loss of diffusivity
than the linear law. A numerical solution of the radial equation for
this field differs from Eq.~(9) by \(4.2\times10^{-7}\).

The distinction between closing the pair equation and evaluating the
drift directly matters here. If we insert the additive field
\(\sum_{j=1}^N\psi(x_j-x_0)\) directly into Eq.~(3) with spherical
integration about the tagged sphere, the quadratic term vanishes. The
increase in pair density at contact contributes \(-5\phi^2\). The
excluded cap in the integral over the other neighbor's dipole
contributes \(+5\phi^2\). In Eq.~(9) the pair density can respond to the
two contact integrals through Eq.~(5). This induced response survives
the cancellation.

\section*{5. The three-body correction}\label{the-three-body-correction}

\subsection*{5.1 Weak formulation}\label{weak-formulation}

Superposition satisfies the bulk equation. At each tracer contact it
cancels the flux from that pair alone. For example, the tracer can touch
sphere 1 while the dipole of sphere 2 still drives flux through that
contact. Write \(\Psi_3=\psi^K+\chi\). The flux errors
\(e_{ij}=\mathbf n_{ij}\cdot(\nabla_i-\nabla_j)\psi^K-b_{ij}\) are
\[e_{01} = \hat{\mathbf r}\cdot\nabla\psi(\mathbf s),\qquad e_{02} = \hat{\mathbf s}\cdot\nabla\psi(\mathbf r),\qquad e_{12} = -\hat{\mathbf q}\cdot[\nabla\psi(\mathbf r) - \nabla\psi(\mathbf s)].\tag{10}\]
Let \(\Omega\) now denote the allowed triplets in relative coordinates
\(z=(\mathbf r,\mathbf s)\). We use the contact measure
\(dS_{ij}=\delta(r_{ij}-2)\,d^6z\), with \(r_{ij}=|x_i-x_j|\). Define
\[\mathcal D[f,g]=\int_\Omega\sum_{i=0}^2\nabla_i f\cdot\nabla_i g\,d^6z,\qquad L(f)=\sum_{i<j}\oint f\,e_{ij}\,dS_{ij}.\tag{11}\]
The remainder cancels the flux errors. With the outward normal pointing
into the excluded region, integration by parts gives
\[\mathcal D[f, \chi] = L(f) \ \ \text{for all }f\in\widehat{\mathcal H},\qquad E_\chi = \mathcal D[\chi, \chi] = L(\chi) \ge 0.\tag{12}\]
The space \(\widehat{\mathcal H}\) is the energy completion of smooth
fields on the closed allowed region with compact support and symmetry
under bath exchange. The contact errors decay at least as \(R^{-3}\) as
the third sphere recedes a distance \(R\). This decay controls the load
in Eq.~(12).

\subsection*{\texorpdfstring{5.2 Three-body contribution to
\(J\)}{5.2 Three-body contribution to J}}\label{three-body-contribution-to-j}

To see the sign of the correction, insert a smooth bath-symmetric test
field \(f\) in the contact response in Eq.~(8). Exchanging the bath
labels makes the two tracer faces contribute equally to \(L(f)\). On the
bath face the same exchange interchanges the two gradients and reverses
\(\hat{\mathbf q}\). Since \(\psi=2u\), the two tracer terms give four
times the \(\mathbf Q_1\) integral and the bath term gives minus four
times the \(\mathbf Q_2\) integral. Thus
\[J[f] = -\tfrac{1}{4}L(f).\tag{13}\] This identity also holds for the
energy solution. On either contact face in \(J[f]\), the kernel decays
as \(R^{-3}\). Its square times the reciprocal trace weight is
integrable, with a radial tail of order \(R^{-2}\,dR\). The trace
estimate (S14) and the Cauchy--Schwarz inequality thus extend each face
integral separately to \(\widehat{\mathcal H}\). Taking \(f=\chi\) gives
\(J[\chi]=-E_\chi/4\) and
\[d_2^{\rm w} = \frac{3}{4} + 3\ln 2 - \frac{9}{32\pi^2}E_\chi.\tag{14}\]
The correction to the coefficient is strictly negative. The flux error
has a fixed nonzero sign on some open patch of a tracer contact. A
nonnegative bump on that patch and its bath-exchanged image has nonzero
load. Hence \(E_\chi>0\). An upper bound on the energy therefore gives a
lower bound on the quadratic coefficient, and conversely.

\subsection*{5.3 Conditions for a physical
interpretation}\label{conditions-for-a-physical-interpretation}

The variational calculation defines \(d_2^{\rm w}\) without invoking the
physical dilute limit. Identifying it with \(d_2\) in Eq.~(1) requires
the following two conditions, collectively called Assumption P.

\textbf{P1 (physical remainder).} After subtracting the isolated
dipoles, the physical triplet response belongs to
\(\widehat{\mathcal H}\) and satisfies Eq.~(12) with its contact traces.
The known decay of the flux errors alone does not establish this
property of the solution.

\textbf{P2 (dilute response).} In the thermodynamic limit the dilute
hierarchy selects the isolated triplet and the spherical-shell integral
in Eq.~(8). Its density expansion through quadratic order commutes with
linear response. This excludes a term such as \(\phi^2\ln\phi\), which
would prevent a finite quadratic coefficient.

Under P1, uniqueness identifies the physical remainder with \(\chi\).
Under P2, the hierarchy then relates this solution to the quadratic term
in the long-time self-diffusivity. The simulations test the combined
prediction at finite precision. They leave open the possibility of a
logarithmic term at second order (supplementary material, Sec. S2.3).
Even the absence of that term would leave the exchange of limits to be
justified.

\section*{6. Variational bounds}\label{variational-bounds}

\subsection*{6.1 Lower bound on energy
(Ritz)}\label{lower-bound-on-energy-ritz}

We approximate the response that restores zero flux by a dipole
\(v=\mathbf e\cdot\mathbf V\). Each term in \(\mathbf V\) is homogeneous
in the separations and the sum is symmetric under exchange of the two
bath labels. Successively higher powers of inverse separation give four
trial spaces, Basis I through Basis IV (supplementary material, Sec.
S1.2).

For any nonzero trial field, Cauchy--Schwarz gives
\(E_\chi\ge L(v)^2/\mathcal D[v,v]\). We optimize the coefficients on
well-resolved eigendirections of the energy matrix and evaluate this
quotient directly on the resulting field. Homogeneity allows us to
integrate over the perimeter \(\rho=r+s+q\) analytically. Rotational
averaging leaves a two-dimensional quadrature over triangle shapes.

\subsection*{6.2 Upper bound on energy (relaxed
residual)}\label{upper-bound-on-energy-relaxed-residual}

A trial field may cancel the flux error at one contact while leaving an
error at another. The residual \(R_v(f)=L(f)-\mathcal D[v,f]\) measures
what remains. Its squared dual norm gives the exact cost of correcting
the trial field,
\[E_\chi = 2L(v) - \mathcal D[v, v] + \|R_v\|_{\mathcal D^*}^2.\tag{15}\]
Both the solution (Lemma S5) and our trial fields belong to the
rotation-covariant dipole space \(\mathcal H\). So does the Riesz
representative \(\chi-v\) of the residual. Restricting the supremum to
this space thus preserves the norm. Within it, retaining only dilation
and rotation lowers the energy and increases the squared dual norm. The
resulting problem separates into rays of constant triangle shape. On a
logarithmic scale, dilation contributes 4 to the coefficient of the
squared field and rotation adds at least 2. The half-line Green function
bounds the residual cost on each ray (supplementary material, Secs. S1.4
and S1.5).

For this upper estimate, we require each ordering of a trial mode to
decay at least as \(R^{-3}\) when any sphere recedes. This sufficient
condition keeps the relaxed norm finite and leaves fewer modes than in
the Ritz calculation.

\subsection*{6.3 Numerical controls}\label{numerical-controls}

When one sphere recedes, the residual density can grow inversely with
the distance to a corner of the triangle shape domain. Polar quadrature
supplies a compensating radial weight. We also integrated the same
fields in the two free side lengths on each contact face, using
high-precision arithmetic and independent derivatives. The variational
inequalities are analytical. The numerical endpoints have no interval
certification.

\emph{Computational assistance.} To check the contact integrals by
independent calculations and to compare fits to the simulation data, the
authors used Claude Opus 5.5--5.6 and Fable 5.2 (Anthropic, through
Claude Code) and GPT 6.1--6.3 (OpenAI, through Codex). The tools also
assisted with literature verification, code development, numerical
execution, data analysis and editing. Gemini Neon (Google, through
Antigravity) also assisted with the final checks and editing.

\FloatBarrier\section*{7. Results}\label{results}

\subsection*{7.1 The quadratic coefficient for identical
spheres}\label{the-quadratic-coefficient-for-identical-spheres}

Closing the pair equation with superposed dipoles gives
\(d_2^K=2.82944\). The three contact conditions reduce this value by
about 1.60, leaving a positive coefficient. Numerical evaluation of Eq.~(14) gives \(1.2300\le d_2^{\rm w}\le1.2301\). The reduction of about
57\% refers to the quadratic coefficient. At \(\phi=0.10\) the
difference between the two quadratic terms amounts to only 1.6\% of the
free diffusivity.

Even the smallest trial space places the coefficient above zero and
below half the superposition value (Table~I). The two estimates approach
one another as the trial space grows. The Ritz energy sets the upper
endpoint of the coefficient and the residual estimate sets the lower
endpoint.

\begin{table}[!htbp]
\caption{Convergence of the quadratic coefficient for identical spheres.
The Ritz and residual columns count the modes before spectral
truncation. The last two columns give the numerical bounds on
\(d_2^{\rm w}\) rounded outward.}
\label{tab:bounds}
\centering
\begin{ruledtabular}
\begin{tabular}{ccccc}
Basis & Ritz modes & Residual modes & Lower & Upper\\
\hline
I & 99 & 72 & 1.0809 & 1.2417 \\
II & 216 & 180 & 1.2215 & 1.2305 \\
III & 381 & 342 & 1.2290 & 1.2302 \\
IV & 1734 & 1671 & 1.2300 & 1.2301 \\
\end{tabular}
\end{ruledtabular}
\end{table}

Independent evaluations of the two Basis IV fields agree within
\(5\times10^{-9}\) in the coefficient (supplementary material, Sec.
S1.3). The remaining gap between the variational estimates is much
larger than this numerical sensitivity.

\subsection*{7.2 Comparison with equilibrium Brownian
dynamics}\label{comparison-with-equilibrium-brownian-dynamics}

We specified the analysis before collecting 96 runs of \(10^5\)
identical spheres at eight volume fractions and three time steps, plus
two size controls. We fitted four lag windows jointly. For each fit we
extrapolated to long time and zero step, then read off the zero-density
intercept. Averaging over polynomial degree and concentration range
gives \(d_2=1.1922\pm0.0764\) {[}Fig.~2(b){]}.

The whole variational interval lies about half a combined uncertainty
above the simulation estimate. The estimate also meets the prespecified
agreement criterion (supplementary material, Sec. S2.3). At this
resolution the simulations distinguish the weak prediction from pair
superposition and the contact approximation. They cannot resolve the
difference between the weak prediction and the fitted parameter 1.272~\cite{r14}.

The combined uncertainty includes statistical scatter, model spread and
sensitivity to the observation window and time step. The largest
contribution comes from the step extrapolation. An error \(\delta c\) in
the linear coefficient shifts the reduced remainder by
\(\delta c/\phi\). We therefore calibrated the residual pair error
independently in dilute systems. Our smallest step, 0.002, has its own
discrete propagator but lies below the range of the calibration runs.

Freeing both residual pair terms in a separate fit gives
\(1.2095\pm0.1779\) with the same model averaging and sensitivity
analysis. Removing the calibration prior more than doubles the combined
uncertainty and puts it above the precision target.

The weights favor fits using all eight fractions. Restricting the
quadratic fit to \(\phi\le0.15\) shifts its intercept by about 0.08.
Replacing the \(t^{-3/2}\) tail by \(1/t\) shifts it by about 0.06 and
raises \(\chi^2\) from 77.3 to 106.5 at the same parameter count.
Substituting both shifts for the model spread and tail contribution
gives a sensitivity scale of 0.125. These fits share observations, so
their shifts include correlated statistical fluctuations. The primary
comparison uses the prespecified uncertainty (supplementary material,
Sec. S2).

The fitted tail amplitude describes a finite range of times. With a free
amplitude, omitting the earliest window gives \(1.221\pm0.053\) for the
full-range quadratic fit (statistical error only). Fixing the amplitude
to a mode-coupling estimate gives a poor fit when the earliest window is
included (supplementary material, Sec. S4).

\FloatBarrier\section*{8. Discussion}\label{discussion}

The positive quadratic coefficient places the self-diffusivity above the
linear prediction at low volume fractions. Two neighbors restrict the
tagged sphere and each other. Closing the pair equation with their
isolated responses captures the sign of the curvature but overestimates
its magnitude. Each isolated response cancels the probability flux at
its own contact while leaving a flux through the other contacts. The
dissipation required to cancel this remaining flux measures how much the
pair prediction must decrease.

The role of a distant neighbor distinguishes self-diffusion from shear
viscosity. In shear, three quadrupolar contributions cancel in the cubic
viscosity coefficient~\cite{r18}. The dipole around a weakly forced sphere
decays more slowly. The constant far-field term cancels on each
spherical shell in the volume integral. It still enters the drift
through the boundary term in Eq.~(8). Even after the three-body
correction, part of the positive pair contribution remains.

Agreement at finite concentration gives little assurance about curvature
at the origin. At \(\phi=0.20\) and 0.30, our diffusivities for 2000
spheres lie closer to the values of Cichocki and Hinsen~\cite{r22} than to
the cubic fit of Ref.~\cite{r14}. Moriguchi~\cite{r23} gives a benchmark at
a finite time step. A cubic fit to our sample describes the
concentration dependence poorly. A quartic term improves the fit, but
the inferred curvature depends strongly on how the time step goes to
zero (supplementary material, Sec. S3).

\section*{9. Conclusions}\label{conclusions}

A second neighbor partly offsets the slowing caused by the first.
Enforcing zero normal current at all three contacts reduces the
quadratic coefficient from 2.83 to 1.23 in the weak problem. Under the
two conditions in Assumption P, this coefficient governs the long-time
self-diffusivity of identical spheres. Equilibrium simulations resolve
the reduction. Their precision depends on how accurately the pair
response can be subtracted at each time step.

\section*{Supplementary Material}\label{supplementary-material}

The supplementary material gives the contact integrals, energy
estimates, numerical checks, simulation protocol and sensitivity
analyses.

\section*{Acknowledgments}\label{acknowledgments}

Julian Olszewski acknowledges support from the University of Illinois
Chicago Chancellor's Undergraduate Research Award.

\clearpage\section*{Author Declarations}\label{author-declarations}

\textbf{Conflict of Interest.} The authors have no conflicts to
disclose.

\textbf{Author Contributions.} Zijian Liu and Julian Olszewski
contributed equally to conceptualization, formal analysis, investigation
and writing the original draft. Julian Olszewski also contributed to
funding acquisition. Jie Xu contributed to conceptualization,
methodology, software, supervision, and reviewing and editing the
manuscript.

\section*{Data Availability}\label{data-availability}

After peer review, the authors will make the final version of the data
and code publicly available through INDIGO, the institutional repository
of the University of Illinois Chicago~\cite{r24}.

\end{document}


\maketitle

Unprefixed equation numbers refer to the main text. We use the common
radius \(a\) and diffusion time \(a^2/D_0\) as units. The response
fields are the coefficients of \(\epsilon\) for a force
\(\mathbf F=k_BT\epsilon\mathbf e/a\) acting on the tagged sphere.
Assumption P connects the weak coefficient \(d_2^{\rm w}\) to the
physical coefficient \(d_2\).

\section{S1. Contact integrals and variational
bounds}\label{s1.-contact-integrals-and-variational-bounds}

\subsection{S1.1 Superposition integrals and face
measures}\label{s1.1-superposition-integrals-and-face-measures}

On allowed configurations the force-free bath pair contributes unity to
the Kirkwood product \(g_{01}g_{02}g_{12}\) at this order. The linear
response is \(\Psi_3^K=\psi(\mathbf r)+\psi(\mathbf s)\). For this
response define \(J_i=\int\nabla u\cdot\mathbf Q_i^{(1)}\,d^3r\), with
\(u=\mathbf e\cdot\mathbf r/r^3\). The substitutions
\(\mu_\theta=\cos\theta\) and \(s=|\mathbf r+2\hat{\mathbf q}|\) reduce
the exposed-cap integrals to rational functions. Closing the pair
equation (5) with this response and integrating shell by shell gives
\[J_1 = \pi^2\Big(\frac{28}{9} - \frac{4}{3}\ln 2\Big),\qquad J_2 = \pi^2\Big(\frac{2}{9} + \frac{4}{3}\ln 2\Big),\qquad J^K = J_2 - J_1 = \frac{2\pi^2}{9}(12\ln 2 - 13),\tag{S1}\]
\[d_2^K = \frac{3}{4} + 3\ln 2 \simeq 2.8294415.\tag{S2}\] The radial
integrand for \(J^K\) is \(\pi^2(r^5-8r^3+32r^2-512)/(12r^3)\) on
\(2<r<4\) and \(512\pi^2/(3r^4)\) on \(r>4\). These regions contribute
\(-19.04227\) and \(8.77298\), respectively. Direct cap integration
reproduces the sum within \(2.3\times10^{-12}\). A Cartesian Sobol
calculation gives \(-10.2677\pm0.0017\).

To see why the spherical prescription matters, integrate
\(\nabla u\cdot\mathbf e\) over a region between an inner sphere and a
large ellipsoid. The boundary integral is \(4\pi(N_{ee}-1/3)\), where
\(N_{ee}=(4\pi)^{-1}\oint u\,\mathbf e\cdot\hat{\mathbf n}\,dS\) on the
ellipsoid. Multiplication by \(-8\pi/3\) and the prefactor in Eq. (8)
shifts the coefficient by \(-12(N_{ee}-1/3)\).

On contact \((i,j)\) write
\(c_v=\mathbf n_{ij}\cdot(\nabla_i-\nabla_j)v\). The flux error in Eq.
(10) is \(e_{ij}=\mathbf e\cdot\mathbf E_{ij}=c_{\psi^K}-b_{ij}\), where
\(b_{0j}=\mathbf e\cdot\mathbf n_{0j}\) and \(b_{12}=0\). The bulk
operator is \(\mathcal L=\sum_{i=0}^2\Delta_i\).

After rotational averaging the volume element is
\(8\pi^2rsq\,dr\,ds\,dq\). Inserting \(\delta(r-2)\) gives
\(16\pi^2sq\,ds\,dq\). On each contact the other two sides \(p,u_b\)
satisfy \(p,u_b\ge2\) and \(|p-u_b|\le2\). Throughout, the contact
measure is the coarea measure
\(dS_{ij}=d\mathcal H^5/|\nabla_z r_{ij}|\). In particular the bath face
\(q=2\) carries a factor \(1/\sqrt2\) relative to Euclidean surface area
in \(z\).

\subsection{S1.2 Ritz and residual
calculations}\label{s1.2-ritz-and-residual-calculations}

For each ordering of \((i,j,k)\) we take nonnegative integer exponents
with \(\lambda+1+\mu+\tau\ge2\) for finite energy (Lemma S4). Our
generating fields have degree \(-(2\lambda+3+\mu+\nu+\tau)\). They are
\[\mathbf V = \Big(\frac{2}{r_{ij}}\Big)^{\lambda+1+\mu}\Big(\frac{2}{r_{ik}}\Big)^{\nu}\Big(\frac{2}{r_{jk}}\Big)^{\tau}(\mathbf n_{ij}\cdot\nabla_z)^\lambda\frac{\mathbf z}{|\mathbf z|^3}\Big|_{\mathbf z=x_k - x_i},\tag{S3}\]
where sphere 0 remains tagged. Exchanging the two bath labels pairs the
six assignments into three symmetrized modes. We round the energy bounds
outward.

\begin{itemize}
\tightlist
\item
  Basis I (\(\lambda,\mu\le1\), \(\nu,\tau\le2\)) has 99 Ritz and 72
  residual modes. The interval is \([55.7174,61.3595]\).
\item
  Basis II (\(\lambda\le2\), \(\mu\le1\), \(\nu,\tau\le3\),
  \(2\lambda+\mu+\nu+\tau\le7\)) has 216 Ritz and 180 residual modes.
  The interval is \([56.1117,56.4235]\).
\item
  Basis III (\(\lambda\le3\), \(\mu\le2\), \(\nu,\tau\le3\),
  \(2\lambda+\mu+\nu+\tau\le8\)) has 381 Ritz and 342 residual modes.
  The interval is \([56.1221,56.1600]\).
\item
  Basis IV (\(\lambda\le5\), \(\mu\le4\), \(\nu,\tau\le5\),
  \(2\lambda+\mu+\nu+\tau\le12\)) has 1734 Ritz and 1671 residual modes.
  The interval is \([56.1242,56.1268]\).
\end{itemize}

For the scalar components \(V_a=\mathbf e\cdot\mathbf V_a\) of the
symmetrized modes, set \(G_{ab}=\mathcal D[V_a,V_b]\) and
\(B_a=L(V_a)\). We solve \(Gc=B\) by a truncated pseudoinverse and
evaluate \(L(v)^2/\mathcal D[v,v]\) on the fitted field. This quotient
allows dependent or zero modes in the basis. We integrate the scale
analytically and average orientations using
\(\langle(\mathbf e\cdot\mathbf A)(\mathbf e\cdot\mathbf B)\rangle=\mathbf A\cdot\mathbf B/3\).
Only the two shape coordinates require quadrature.

Integration by parts gives the residual
\[R_v(f)=L(f)-\mathcal D[v,f]=\int_\Omega f\,\mathcal L v\,d^6z+\sum_{i<j}\oint f(e_{ij}+c_v)\,dS_{ij}.\tag{S4}\]
The sign follows from the outward normal of the allowed domain. For the
covariant fields below the relaxed estimate \(\Upsilon(v)\) bounds the
squared dual norm in
\(E_\chi=2L(v)-\mathcal D[v,v]+\|R_v\|_{\mathcal D^*}^2\).

For the residual modes we require \(\lambda+1+\mu+\tau\ge3\) and exclude
\((0,\mu,0,0)\). Each ordering then decays at least as \(R_g^{-3}\) when
any sphere recedes, independently of cancellations. We used a relative
spectral cutoff of \(10^{-14}\) for the Ritz calculation and for the two
smaller residual problems, and \(10^{-15}\) for the residual in Bases
III and IV. For Basis IV we assembled the matrices by order-14
quadrature on contact strips and scaled them to unit diagonal. The
cutoffs retained 562 Ritz and 671 residual directions.

\subsection{S1.3 Numerical controls}\label{s1.3-numerical-controls}

\emph{Endpoint evaluation.} For the two Basis IV fields we integrated
each ray analytically in scale. A polar rule of order 32 on the shape
domain gave \(L^2/\mathcal D=56.12422270\) and
\(2L-\mathcal D+\Upsilon=56.12677466\). We checked these energies
independently by differentiating in the three side lengths and
integrating over the contacts. In units of the diameter the two free
sides on each half-face are \(u=1/x\) and \(v=u+t\) with \(0<x,t<1\). We
used tensor Gauss quadrature in \(x,t\) with 42 decimal digits at orders
18 and 24 and 48 digits at order 30. Both endpoints varied by less than
\(3\times10^{-14}\).

For the stored coefficients the contact integrals also admit an analytic
check. After sorting the two free sides, the Laurent moments reduce to
rational combinations of \(1,\ln 2,\pi^2\) times a common angular
factor. They give \(L=56.12422305985\) for the Ritz field and
\(56.13717054400\) for the residual field. Direct integration gives
\(1.23002025034\) and \(1.23009297695\) for the lower and upper
coefficient endpoints. The polar calculation agrees within
\(5\times10^{-9}\). These comparisons test numerical convergence at
fixed fields. They do not certify quadrature errors.

\emph{Checks of the contact terms and relaxation.}

\begin{enumerate}
\def\labelenumi{\arabic{enumi}.}
\tightlist
\item
  \emph{Green identity.} The relative residual in
  \(\mathcal D[f_a,g_b]+\int f_a\mathcal L g_b+\sum_{\rm faces}\oint f_a c_{g_b}=0\)
  is below \(3.1\times10^{-15}\) for 18 modes.
\item
  \emph{Pair condition.} Changing the isolated dipole amplitude from 2
  produces a nonzero contact residual.
\item
  \emph{Contact pairing.} We integrated \(J[f]\) on tracer-centered
  spheres and evaluated \(L(f)\) on contact strips by automatic
  differentiation. On 23 modes with nonzero load, \(-4J[f]/L(f)\)
  differs from unity by less than \(5\times10^{-13}\).
\item
  \emph{Shape decomposition.} For a random trial vector in Basis I, the
  direct residual and its reconstruction from the shape integrals differ
  by less than \(2.1\times10^{-3}\) in relative terms at \(n_q=12\).
\item
  \emph{Remote corners.} With \(P\) the shortest separation, halving the
  cutoff in \(\xi=P/\rho\) reduced the integrated corner contribution by
  a factor of 0.502. Centering the polar rule at the remote corner
  resolves the integrable singularity. For the Basis III residual
  energy, a graded rule with 13 halvings and a separate 40-digit
  calculation agree with polar order 48 within \(5\times10^{-8}\).
\item
  \emph{Trace and corner checks.} For \(f=R_g^{-m}\) with
  \(m=3,\ldots,6\), the ratio of the boundary integral in (S14) to the
  energy agrees with \((m-2)/m^2\) to within \(2\times10^{-15}\) in
  absolute terms. Refining the face quadrature changes \(\mathcal M\) by
  less than \(2\times10^{-8}\) in relative terms. In Basis III, 32 of
  the 35 nonzero modes outside the restricted space show a divergent
  \(\xi^{-3}\) residual density. In the remaining three, bath exchange
  cancels the leading term.
\item
  \emph{Rotation and relaxation.} We checked the rotation derivatives on
  120 general, 60 nearly collinear and 40 collinear configurations.
  Relative errors were below \(5\times10^{-10}\). For a fixed Basis III
  field, we integrated along each ray in (S12). The ratio of the full to
  the relaxed energy exceeded 1.22 at all 3456 shape nodes. Independent
  30-digit quadrature checks the kernel integrals in (S13).
\end{enumerate}

\subsection{S1.4 Derivation of the relaxation
inequality}\label{s1.4-derivation-of-the-relaxation-inequality}

Projecting the gradient onto dilation and rotation gives a lower bound
on the energy and hence an upper bound on the squared residual norm.

\emph{Setting.} Write \(\bar x=(x_0+x_1+x_2)/3\) and \(y_i=x_i-\bar x\).
The size and shape variables are
\[R_g^2=\sum_i|y_i|^2=\frac{r^2+s^2+q^2}{3},\qquad S=\sum_i y_i y_i^T.\tag{S5}\]
In the triangle plane \(S\) has eigenvalues \(S_1\ge S_2\ge0\) with sum
\(R_g^2\). The normal eigenvalue vanishes. Only collinear configurations
have \(S_2=0\). We call a translation-invariant vector field covariant
when \(\mathbf V(gx)=g\mathbf V(x)\) for every rotation \(g\). The trial
fields and pair fields have this property, as does the vector
representing the weak solution (Lemma S5). Write
\(|\nabla_i\mathbf V|^2=\sum_{c,d}(\partial V_d/\partial x_{i,c})^2\)
and \(\mathfrak D\mathbf V=\sum_i x_i\cdot\nabla_i\mathbf V\).

\textbf{Lemma S1.} Let \(\mathbf V\) be covariant and continuously
differentiable near a configuration with \(R_g^2 > 0\). Then
\[\sum_i|\nabla_i\mathbf V|^2 \ge \frac{|\mathfrak D\mathbf V|^2}{R_g^2} + \Big(2 + \frac{S_2}{S_1}\Big)\frac{|\mathbf V|^2}{R_g^2} \ge \frac{|\mathfrak D\mathbf V|^2 + 2|\mathbf V|^2}{R_g^2}.\tag{S6}\]

\emph{Derivation.} \emph{Step (i).} For each Cartesian component \(c\),
collect the three gradients in
\[g_c = (\nabla_0 V_c,\;\nabla_1 V_c,\;\nabla_2 V_c)\in\mathbb R^9,\tag{S7}\]
so the left side of (S6) equals \(\sum_c |g_c|^2\). Define the dilation
vector \(\boldsymbol\delta = (y_0, y_1, y_2)\) and rotation vectors
\(\boldsymbol\zeta_b = (\mathbf e_b\times y_0, \mathbf e_b\times y_1, \mathbf e_b\times y_2)\)
(\(b = 1, 2, 3\)). Direct calculation shows
\[\boldsymbol\delta\cdot\boldsymbol\delta = R_g^2,\qquad \boldsymbol\delta\cdot\boldsymbol\zeta_b = 0,\qquad \boldsymbol\zeta_b\cdot\boldsymbol\zeta_d = I_{bd},\qquad I = R_g^2\mathbf 1 - S,\tag{S8}\]
so \(\boldsymbol\delta\) is orthogonal to the rotational span, whose
Gram matrix is the inertia tensor \(I\).

\emph{Step (ii).} Translation invariance and rotation covariance give
\[g_c\cdot\boldsymbol\delta = (\mathfrak D\mathbf V)_c,\qquad g_c\cdot\boldsymbol\zeta_b = \frac{d}{d\theta}V_c(g_\theta x)\Big|_{\theta=0} = (\mathbf e_b\times\mathbf V)_c.\tag{S9}\]

\emph{Step (iii).} At any non-collinear triangle, \(I\) has positive
eigenvalues \(S_2\) (along major axis \(\mathbf u_1\) of \(S\)), \(S_1\)
(axis \(\mathbf u_2\)), and \(S_1 + S_2 = R_g^2\) (normal
\(\mathbf n\)). Orthogonal projection onto
\(\mathrm{span}\{\boldsymbol\delta, \boldsymbol\zeta_1, \boldsymbol\zeta_2, \boldsymbol\zeta_3\}\)
gives
\[|g_c|^2 \ge \frac{(g_c\cdot\boldsymbol\delta)^2}{R_g^2} + \sum_{b,d} (g_c\cdot\boldsymbol\zeta_b)(I^{-1})_{bd}(g_c\cdot\boldsymbol\zeta_d).\tag{S10}\]
Summing over \(c\) introduces
\(N_{bd} = (\mathbf e_b\times\mathbf V)\cdot(\mathbf e_d\times\mathbf V) = |\mathbf V|^2\delta_{bd} - V_b V_d\).
In the principal frame \((V_1, V_2, V_n)\),
\[\mathrm{tr}(I^{-1}N) = V_1^2\Big(\frac{1}{S_1} + \frac{1}{R_g^2}\Big) + V_2^2\Big(\frac{1}{S_2} + \frac{1}{R_g^2}\Big) + V_n^2\Big(\frac{1}{S_1} + \frac{1}{S_2}\Big) \ge \Big(2 + \frac{S_2}{S_1}\Big)\frac{|\mathbf V|^2}{R_g^2},\tag{S11}\]
using \(S_2 \le S_1 \le R_g^2\), giving (S6).

\emph{Step (iv).} At collinear configurations, covariance forces
\(\mathbf V\) to lie along the line of centers (\(\mathbf u_1\)), while
rotations about \(\mathbf u_2\) and \(\mathbf n\) give orthogonal
vectors of squared norm \(R_g^2\), yielding (S6) with \(S_2 = 0\).
\(\square\)

\emph{Half-line form.} Let \(\rho=r+s+q\) and
\((r,s,q)=\frac\rho2(\alpha_1+\alpha_2,\alpha_1+\alpha_3,\alpha_2+\alpha_3)\)
with nonnegative \(\alpha_i\) summing to one. Each vertex of this
simplex corresponds to a distant sphere and a close pair. Integrating
out rotations gives \(\rho^5\,d\rho\,d\mu(\alpha)\) with
\(d\mu=2\pi^2q_0\,d\alpha_1\,d\alpha_2\) and \(q_0=rsq/\rho^3\). Each
ray enters \(\Omega\) at \(\rho_{\min}(\alpha)\). Set
\(x=\ln(\rho/\rho_{\min})\), \(\mathbf W(x)=\rho^2\mathbf V\) and
\(h(\alpha)=R_g/\rho\). For \(f=\mathbf e\cdot\mathbf V\) with
\(\mathbf V\) smooth, covariant and compactly supported, averaging the
projection over orientations gives a factor of \(1/3\). Applying (S6)
and integrating the cross term yields \[\begin{aligned}
\mathcal D[f,f]&\ge\frac13\int\frac{d\mu}{h^2}\int_0^\infty\big(|\mathbf W'-2\mathbf W|^2+2|\mathbf W|^2\big)\,dx\\
&=\frac13\int\frac{d\mu}{h^2}\left[\int_0^\infty\big(|\mathbf W'|^2+6|\mathbf W|^2\big)\,dx+2|\mathbf W(0)|^2\right].
\end{aligned}\tag{S12}\]

\emph{Ray dual norm.} Write \(\omega=\sqrt6\). The scalar Green function
of the half-line form is
\(K(x,y)=[e^{-\omega|x-y|}+\frac{\omega-2}{\omega+2}e^{-\omega(x+y)}]/(2\omega)\).
It satisfies \(K(0,0)=1/(\omega+2)\). For a load
\(\ell(\mathbf W)=\int_0^\infty\mathbf A_{\rm rad}\cdot\mathbf W\,dx+\mathbf b\cdot\mathbf W(0)\),
the squared dual norm is
\[\|\ell\|_\alpha^2 = \int_0^\infty\!\!\int_0^\infty \mathbf A_{\rm rad}(x)\cdot\mathbf A_{\rm rad}(y)K(x,y)\,dx\,dy + 2\mathbf b\cdot\int_0^\infty K(0,x)\mathbf A_{\rm rad}(x)\,dx + \frac{|\mathbf b|^2}{\omega + 2}.\tag{S13}\]
For a mode of degree \(-k\), \(\mathbf A_{\rm rad}\) varies as
\(e^{-px}\) with \(p=k-2>0\). Evaluating the kernel against these
exponentials gives algebraic factors involving \(\sqrt6\).

\textbf{Proposition S1.} Let \(v = \mathbf e\cdot\mathbf U\) be a finite
linear combination of modes, let \(\widehat{\mathcal H}\) be the
admissible space of Eq. (12), and let
\(\mathcal H \subset \widehat{\mathcal H}\) be its covariant subspace
(the energy closure of compactly supported smooth covariant
bath-symmetric fields). We require three properties.

\begin{itemize}
\tightlist
\item
  \textbf{(H1)} \(L\) is bounded on \(\widehat{\mathcal H}\) so Eq. (12)
  has a unique solution \(\chi \in \widehat{\mathcal H}\),
  \(\chi \in \mathcal H\), and \(v \in \mathcal H\).
\item
  \textbf{(H2)} On the dense covariant class,
  \(R_v(f) = \frac{1}{3}\int d\mu(\alpha)\,\ell_\alpha(\mathbf W)\) with
  bulk density \(\mathbf A_{\rm rad} = \rho^4\mathcal L\mathbf U\) and
  contact datum
  \(\mathbf b = \frac{1}{2}\rho_{\min}^4(\mathbf E + \mathbf c_{\mathbf U})\).
\item
  \textbf{(H3)}
  \(\Upsilon(v) = \frac{1}{3}\int d\mu(\alpha)\,h^2(\alpha)\|\ell_\alpha\|_\alpha^2 < \infty\).
\end{itemize}

Then \(\mathcal D[\chi - v, \chi - v] \le \Upsilon(v)\) and
\(E_\chi \le 2L(v) - \mathcal D[v, v] + \Upsilon(v)\).

\emph{Derivation.} Cauchy--Schwarz along the rays and over shapes,
followed by (S12), gives \(R_v(f)^2\le\Upsilon(v)\mathcal D[f,f]\) on
the dense covariant class. The Riesz representative \(f_*=\chi-v\) lies
in \(\mathcal H\) by (H1), so restricting the residual to this subspace
preserves its dual norm. Taking an approximating sequence converging to
\(f_*\) in energy gives
\(\mathcal D[f_*,f_*]^2\le\Upsilon(v)\mathcal D[f_*,f_*]\) by
continuity. \(\square\)

\subsection{S1.5 Energy space, trace estimate, and finite relaxed
norm}\label{s1.5-energy-space-trace-estimate-and-finite-relaxed-norm}

We now verify the three hypotheses of Proposition S1.

\emph{Coordinates and domain.} For \(z=(\mathbf r,\mathbf s)\), the
energy density is \(\nabla f\cdot\mathsf A\nabla f\) with diagonal
blocks \(2I_3\) and off-diagonal blocks \(I_3\). Direct inversion gives
\(z\cdot\mathsf A^{-1}z=R_g^2\). On each active face
\(g_{cd}=r_{cd}=2\), \(z\cdot\nabla g_{cd}=2\). The common transverse
direction gives a local Lipschitz graph even where faces meet.
Intersections carry zero face measure.

For fixed shape, \(g_{cd}=\rho\,\xi\) on the first active pair, so
\(\rho_{\min}=2/\xi\). Inserting the contact delta in
\(\rho^5d\rho\,d\mu\) gives \(\rho_{\min}^6d\mu/2\). Substituting
\(f=\rho^{-2}\mathbf e\cdot\mathbf W\) and \(d\rho=\rho\,dx\) in the
residual gives precisely the bulk and boundary terms of (H2).

\textbf{Lemma S2.} For any smooth compactly supported field \(f\) on
\(\overline\Omega\),
\[\int_\Omega \frac{f^2}{R_g^2}\,d^6z \le \frac{1}{4}\mathcal D[f,f],\qquad \sum_{\rm faces}\oint \frac{f^2}{R_g^2}\,dS_{cd} \le \frac{1}{8}\mathcal D[f,f].\tag{S14}\]

\emph{Derivation.} Applying the divergence theorem to \(f^2 z/R_g^2\)
(using \(\nabla\cdot(z/R_g^2) = 4/R_g^2\) in \(\mathbb R^6\) and outward
normal \(\boldsymbol\nu = -\nabla g_{cd}/|\nabla g_{cd}|\)) yields
\(4\Theta + 2\sum\oint f^2 R_g^{-2}\,dS_{cd} = -2\int f(z\cdot\nabla f)/R_g^2 \le 2\Theta^{1/2}\mathcal D[f,f]^{1/2}\)
where \(\Theta = \int_\Omega f^2 R_g^{-2}\,d^6z\). Hence
\(\Theta \le \mathcal D/4\) and the face sum is bounded by
\(\Theta^{1/2}\mathcal D^{1/2} - 2\Theta \le \mathcal D/8\). \(\square\)

Thus \(\widehat{\mathcal H}\) embeds continuously into
\(L^2(\Omega, R_g^{-2}\,d^6z)\) with continuous weighted boundary traces
obeying (S14).

\textbf{Lemma S3.} The contact load satisfies
\[\mathcal M = \sum_{\rm faces}\oint e_{cd}^2 R_g^2\,dS_{cd} < \infty,\qquad |L(f)| \le (\mathcal M/8)^{1/2}\mathcal D[f,f]^{1/2}\ \text{on }\widehat{\mathcal H},\qquad E_\chi \le \frac{\mathcal M}{8}.\tag{S15}\]
Hence Eq. (12) admits a unique solution \(\chi\in\widehat{\mathcal H}\)
by the Riesz representation theorem.

\emph{Derivation.} The own-pair flux cancels the applied force at each
tracer contact, leaving \(|\mathbf E_{01}|=O(|\mathbf s|^{-3})\) and its
exchanged counterpart. On the bath face the two dipole gradients in Eq.
(10) differ by \(O(|\mathbf r|^{-4})\) since their arguments are
separated by two radii. At remote distance \(R\) the weighted square
thus contributes at most a constant times \(R^{-2}dR\) after angular
integration. Cauchy--Schwarz and (S14) give (S15). Numerical integration
gives \(\mathcal M\simeq2089.8474\) and \(\mathcal M/8\simeq261.23\).
\(\square\)

\emph{Contact integrals in Eq. (13).} On each of \(s=2\) and \(q=2\),
the individual kernel \(\nabla u(\mathbf r)\) decays as \(R^{-3}\) at
large separation. Its squared norm times \(R_g^2\,dS_{ij}\) contributes
\(O(R^{-2})\,dR\). By (S14) and Cauchy--Schwarz, both pairings with
\(f\) converge absolutely and are continuous on
\(\widehat{\mathcal H}\). Thus the identity extends to \(f=\chi\) with
each integral separately defined. The constant far-field term of the
superposition calculation still requires the spherical prescription.

\textbf{Lemma S4.} Every bath-symmetrized trial mode with
\(\lambda + 1 + \mu + \tau \ge 2\) satisfies
\(v = \mathbf e\cdot\mathbf V \in \mathcal H\), and \(L(v)\) equals its
absolutely convergent contact integral.

\emph{Derivation.} On each sector where \((c, d)\) is the closest pair
(\(P = r_{cd}\ge 2\)) and \(\mathbf y = x_m - (x_c + x_d)/2\)
(\(|\mathbf y| \ge \frac{\sqrt{3}}{2}P\)), derivatives of order
\(|\beta| \le 2\) satisfy
\[|\partial^\beta \mathbf V| \le C\,P^{-d_{cd} - |\beta|}\,|\mathbf y|^{-\gamma_m},\tag{S16}\]
where \(\gamma_j=\lambda+1+\mu+\tau\), \(\gamma_k=\lambda+2+\nu+\tau\),
\(\gamma_i=2\lambda+3+\mu+\nu\) and
\(d_{cd}=2\lambda+3+\mu+\nu+\tau-\gamma_m\). Both distances to the
remote particle are comparable to \(Y=|\mathbf y|\). Differentiation of
the homogeneous factors costs at most \(C/P\) per derivative. With
\(\gamma_m\ge2\) and \(d_{cd}+\gamma_m\ge3\), the energy is bounded by a
constant times
\[\int_2^\infty P^{-2d_{cd}}\left(\int_{\sqrt3 P/2}^\infty Y^{2-2\gamma_m}\,dY\right)dP=C_{\gamma_m}\int_2^\infty P^{3-2(d_{cd}+\gamma_m)}\,dP<\infty.\tag{S17}\]
The same bound controls \(v^2/\rho^2\). Thus a smooth cutoff
\(\vartheta(\rho/R_c)v\) converges in energy as \(R_c\to\infty\). The
trace bound and Cauchy--Schwarz give absolute convergence on the faces.
\(\square\)

\textbf{Lemma S5.} The weak solution of Eq. (12) has the covariant form
\(\chi = \mathbf e\cdot\mathbf V_\chi\) and lies in \(\mathcal H\).

\emph{Derivation.} The load is bath symmetric and linear in the force
vector \(\mathbf e\). Uniqueness gives
\(\chi_{\mathbf e}=\mathbf e\cdot\mathbf V_\chi\), where the components
of \(\mathbf V_\chi\) are the three coordinate solutions. Rotation
invariance gives \(\chi_{g\mathbf e}(gz)=\chi_{\mathbf e}(z)\), so
\(\mathbf V_\chi\) is covariant. Assemble smooth, compactly supported,
bath-symmetric approximations of the three components into
\(\mathbf W_n\). Average over rotations with normalized Haar measure to
form \(\mathbf W_n^\sharp(z)=\int g\mathbf W_n(g^{-1}z)\,dg\). This
average preserves smoothness and bath symmetry. Its support lies in the
compact rotation orbit of the original support. Rotations act
isometrically, so the average contracts the energy norm and fixes
\(\mathbf V_\chi\). Hence
\(\mathbf e\cdot\mathbf W_n^\sharp\to\chi_{\mathbf e}\) in energy.
\(\square\)

\textbf{Proposition S2.} For any finite linear combination \(v\) of
restricted trial modes (\(\lambda + 1 + \mu + \tau \ge 3\) and
\((\lambda,\nu,\tau) \ne (0,0,0)\)), \(\Upsilon(v) < \infty\). Near each
far-sphere corner (\(\xi \to 0\)), the relaxed residual density behaves
as \(O(\xi^{-1})\), giving tail contribution \(O(\xi_*)\) over
\(\xi < \xi_*\).

\emph{Derivation.} Cauchy--Schwarz in the bulk and the boundary term of
the half-line energy imply
\[\|\ell_\alpha\|_\alpha\le\omega^{-1}\sum_k|\mathbf A_k|(2p_k)^{-1/2}+|\mathbf b|/\sqrt2.\tag{S18}\]
Here \(\mathbf A_k\) multiplies \(e^{-p_kx}\) in the bulk density. Near
a corner \(P=2\), \(\rho_{\min}=2/\xi\) and
\(|\mathbf y|\ge\rho_{\min}/4\) for \(\xi\le1/4\). All remote exponents
are at least 3. Equation (S16) gives
\(|\mathcal L\mathbf V|+|\mathbf c_{\mathbf V}|\le C\rho_{\min}^{-3}\)
at contact. Multiplication by \(\rho_{\min}^4\) in (H2), with Lemma S3,
gives \(|\mathbf A_k|+|\mathbf b|=O(\xi^{-1})\). Since \(q_0\le\xi/4\)
and \(h\) is bounded, the density \(q_0h^2\|\ell_\alpha\|_\alpha^2\) is
at most \(O(\xi^{-1})\). The remaining area element is proportional to
\(\xi\,d\xi\) times an angular measure, so the corner integral is
finite. \(\square\)

\emph{Scope.} The variational inequalities apply to the weak problem for
identical spheres. Numerical evaluation introduces quadrature error.
Identification with the physical coefficient requires the two additional
conditions in the main text.

\section{S2. Prospective Brownian dynamics
study}\label{s2.-prospective-brownian-dynamics-study}

\subsection{S2.1 Self-diffusion and pair
calibration}\label{s2.1-self-diffusion-and-pair-calibration}

\emph{Measurement.} We averaged over all spheres in unforced equilibrium
simulations. The observable \(D_w\) is the mean of
\(D(t)=\tfrac16\,d\langle|\Delta x(t)|^2\rangle/dt\) over
\([t_w,t_w+1)\), in units of \(D_0\). After each Gaussian step we
reflected overlapping pairs about contact (\(r\mapsto4-r\)). Each pass
evaluated all overlaps at its start and applied the corrections
simultaneously. In all 98 runs, every step finished within 14 passes and
the final overlap count was zero.

\emph{Collision estimator.} For each sphere let \(\mathbf u\) be its
unwrapped displacement from the reference snapshot through the free step
and \(\mathbf c\) its total contact correction in that step. Summing
over spheres and steps in a block of duration \(T\) gives
\(D_w=1+\sum(2\mathbf u\cdot\mathbf c+|\mathbf c|^2)/(6NT)\). We
replaced the free increment contribution by its expectation, unity.

\emph{Discrete pair response.} To remove the term linear in \(\phi\) at
each step we evolved the relative separation by a radial Markov chain. A
free step convolves with a three-dimensional Gaussian of component
variance \(4\Delta t\). We propagated the density \(\mu\) and the first
moment \(f(r)\hat{\mathbf r}\) of the initial separation weighted by the
transition density. These are the scalar and dipolar channels of the
convolution. On reflection from \(r<2\) to \(r'=4-r\), both channels
acquire the volume factor \((r/r')^2\).

We initialized \(\mu\) at unity for \(r\ge2\) and zero inside contact,
evolved it for 40 time units and set \(f=r\mu\). The radial grid ended
at 100. We reset \((\mu,f)\) to \((1,r)\) for
\(r > 99 - 12\sqrt{4\Delta t}\). With superscript \(*\) denoting the
free step before reflection, the contribution at step \(j\) and the
unit-window response are
\[C_j=4\pi\int_0^2 r^2\left[(2-r)(r\mu^*-f^*)+(2-r)^2\mu^*\right]dr,\qquad
\bar G_w=-\frac{1}{16\pi}\sum_{j\in w}C_j.\tag{S19}\] We used
trapezoidal quadrature and combined the two grid estimates as
\((4\bar G_{w,0.01}-\bar G_{w,0.02})/3\). At \(\Delta t=0.002\) this
gives 0.97309, 0.98252, 0.98621 and 0.98757 for windows starting at 8,
16, 32 and 64.

\emph{Calibration.} In 108 independent dilute runs with \(10^5\) spheres
and 1200 time units each, we varied the step from 0.004 to 0.100 at
three volume fractions (Table S1). For each step we fitted seven windows
starting at 1, 2, 4, 8, 16, 32 and 64 by generalized least squares,
retaining their covariance.
\[R_w = \frac{D_w - 1 + 2\phi\bar G_w(\Delta t)}{\phi} = \Delta_w + Z_w\phi.\tag{S20}\]
We fitted a common relative discrepancy \(\delta\) to the seven
intercepts through \(\Delta_w=-2\bar G_w\delta\). The largest
discrepancy was 2.3 standard errors at step 0.020. The test of linearity
in \(\phi\) at this step gave \(p=0.020\). Omitting that step from the
calibration in a post hoc refit gave \(d_2=1.190\pm0.071\) with combined
uncertainty.

\emph{Calibration prior.} Inverse-variance weighting gave
\(\delta=0.00029882-0.049940\Delta t+0.42144\Delta t^2\). We used the
quadratic term only in calibration. Multiplying the intercept and slope
by \(-2(0.97)\), using a representative late-window response of 0.97,
gave the Gaussian prior for \((\eta,a_{\Delta t})\) with mean and
covariance
\[\boldsymbol\mu_p=\begin{pmatrix}-0.00057971\\0.096884\end{pmatrix},\qquad
V_p=\begin{pmatrix}1.11499\times10^{-6}&-7.57092\times10^{-5}\\-7.57092\times10^{-5}&0.00787580\end{pmatrix}.\tag{S21}\]
The first variance includes an allowance for an omitted \(\phi^2\) term
in \(R_w\). A unit quadratic term shifts the intercept in an equally
weighted linear fit at the three fractions by \(-8.3333\times10^{-5}\).
Assuming a coefficient of magnitude at most 2, we added
\((2\times8.3333\times10^{-5})^2\) to the variance of \(\eta\). The
design sensitivity \(j=(34,-0.104)\) gave \(\sqrt{jV_pj^T}=0.044\),
above the target of 0.04. The joint fit incorporates this uncertainty
once through the prior. At step 0.002 the chain calculation is direct,
but the prior extrapolates below 0.004.

\begin{table}[!htbp]\centering\small\setlength{\tabcolsep}{4pt}
\caption{Pair calibration at \(\phi=0.005,0.010,0.015\). The common
correction \(\delta\) uses all seven windows. \(\Delta^E\) and
\(\Delta^L\) are covariance-weighted means of \(\Delta_w\) over the
first three and last four windows. \newline\textbf{Alt text.} The relative
correction changes sign and is most negative at step
0.020.}
\begin{tabular}{@{}
  >{\raggedright\arraybackslash}p{(\linewidth - 12\tabcolsep) * \real{0.1429}}
  >{\raggedright\arraybackslash}p{(\linewidth - 12\tabcolsep) * \real{0.1429}}
  >{\raggedright\arraybackslash}p{(\linewidth - 12\tabcolsep) * \real{0.1429}}
  >{\raggedright\arraybackslash}p{(\linewidth - 12\tabcolsep) * \real{0.1429}}
  >{\raggedright\arraybackslash}p{(\linewidth - 12\tabcolsep) * \real{0.1429}}
  >{\raggedright\arraybackslash}p{(\linewidth - 12\tabcolsep) * \real{0.1429}}
  >{\raggedright\arraybackslash}p{(\linewidth - 12\tabcolsep) * \real{0.1429}}@{}}
\toprule\noalign{}
\begin{minipage}[b]{\linewidth}\raggedright
\(\Delta t\)
\end{minipage} & \begin{minipage}[b]{\linewidth}\raggedright
Runs per \(\phi\)
\end{minipage} & \begin{minipage}[b]{\linewidth}\raggedright
\(\delta\) (\(10^{-3}\))
\end{minipage} & \begin{minipage}[b]{\linewidth}\raggedright
Fit \(\chi^2\) (6 dof), \(p\)
\end{minipage} & \begin{minipage}[b]{\linewidth}\raggedright
\(\Delta^E\) (\(10^{-3}\))
\end{minipage} & \begin{minipage}[b]{\linewidth}\raggedright
\(\Delta^L\) (\(10^{-3}\))
\end{minipage} & \begin{minipage}[b]{\linewidth}\raggedright
Linearity \(\chi^2\) (7 dof)
\end{minipage} \\
\midrule\noalign{}
0.004 & 8 & \(+0.34\pm0.54\) & 1.9, 0.93 & \(-0.53\pm0.92\) &
\(-0.33\pm2.54\) & 2.3 \\
0.008 & 10 & \(+0.09\pm0.50\) & 4.3, 0.63 & \(-0.16\pm0.83\) &
\(+3.40\pm2.42\) & 4.3 \\
0.020 & 10 & \(-1.30\pm0.55\) & 6.8, 0.34 & \(+2.08\pm0.85\) &
\(-0.10\pm2.33\) & 16.6 \\
0.050 & 4 & \(+0.53\pm1.14\) & 7.9, 0.24 & \(-0.70\pm1.45\) &
\(+3.10\pm3.78\) & 6.5 \\
0.100 & 4 & \(-1.15\pm1.72\) & 4.0, 0.67 & \(+1.09\pm1.43\) &
\(-2.96\pm3.59\) & 9.9 \\
\bottomrule\noalign{}
\end{tabular}\end{table}

\subsection{S2.2 Prospective design and model
weights}\label{s2.2-prospective-design-and-model-weights}

Four rounds with independent seeds covered eight volume fractions (0.03,
0.04, 0.06, 0.08, 0.10, 0.15, 0.20 and 0.25) and three steps. Rounding
to whole blocks gave exposures of 1.34, 1.25, 1, 1, 1, 1, 0.78 and 0.75
relative to the exposure at \(\phi=0.06\). Steps 0.008, 0.004 and 0.002
accounted for 26.54\%, 34.23\% and 39.23\% of the total. The 96 main
runs used \(10^5\) spheres each and a total of \(2.08\times10^9\)
sphere-time units. Two controls used 12,500 spheres.

After 70 time units of equilibration, we collected 20-unit blocks. All
runs met the overlap and completion checks. No block deviated from its
run median by more than 0.05 at any lag. We pooled runs at each fraction
and step. We formed complete batches of four consecutive blocks within
each run. For each fraction, step and window we divided the variance of
the mean estimated from these batches by the corresponding estimate from
all single blocks. The average ratio, 1.0576, multiplied the data
covariance matrices in the main fits.

For windows starting at \(t_w=8,16,32,64\), we used
\(Y_w=(D_w-1+2\phi\bar G_w)/\phi^2\). The window mean of \(t^{-3/2}\) is
\(h_w=2[t_w^{-1/2}-(t_w+1)^{-1/2}]\). We used generalized least squares
with the calibration prior to fit
\[Y_w(\phi, \Delta t) = \sum_{m=0}^k d_{m+2}\phi^m + (b_0 + b_1\phi)\Delta t + \frac{\eta + a_{\Delta t}\Delta t}{\phi} + (B_0 + B_1\phi + B_2\phi^2)h_w.\tag{S22}\]
The polynomial estimates the reduced remainder \(z_0(\phi)\), with
intercept \(d_2\). The dash-dotted curve and diamond in Fig. 2(a) show
this polynomial and its intercept for the highest-weight fit. We
averaged over three degrees and four upper concentration cutoffs,
requiring at least \(k+2\) fractions per fit (Table S2). The weights are
proportional to
\(\exp[-(\chi^2+\chi^2_{\rm prior}+2p_{\rm fit}+2n_{\rm cut})/2]\),
where \(p_{\rm fit}\) counts parameters and \(n_{\rm cut}\) counts
omitted observations. The exclusion penalty gives the full-range
quadratic and cubic fits 99.7\% of the weight. In the highest-weight
fit, the correlated tail coefficients \(B_0,B_1,B_2\) are
\(-6.53\pm0.64\), \(16.1\pm7.2\) and \(-4.8\pm19.3\) (marginal standard
errors). These amplitudes describe the remainder after subtraction of
the pair response, which already contains the leading dilute tail.

\begin{table}[!htbp]\centering\small\setlength{\tabcolsep}{4pt}
\caption{Fits to the prospective data. Errors are statistical. Here and
in Table S3 the nominal \(p\) values use data residuals and
\(n_{\rm data}-p_{\rm fit}\) degrees of freedom. Only the model weights
include the additional calibration penalty in their fit statistic.
\newline\textbf{Alt text.} The two dominant fits give similar intercepts.
Restricting the range to 0.15 raises the intercepts.}
\begin{tabular}{@{}
  >{\raggedright\arraybackslash}p{(\linewidth - 10\tabcolsep) * \real{0.1667}}
  >{\raggedright\arraybackslash}p{(\linewidth - 10\tabcolsep) * \real{0.1667}}
  >{\raggedright\arraybackslash}p{(\linewidth - 10\tabcolsep) * \real{0.1667}}
  >{\raggedright\arraybackslash}p{(\linewidth - 10\tabcolsep) * \real{0.1667}}
  >{\raggedright\arraybackslash}p{(\linewidth - 10\tabcolsep) * \real{0.1667}}
  >{\raggedright\arraybackslash}p{(\linewidth - 10\tabcolsep) * \real{0.1667}}@{}}
\toprule\noalign{}
\begin{minipage}[b]{\linewidth}\raggedright
Degree \(k\)
\end{minipage} & \begin{minipage}[b]{\linewidth}\raggedright
Cutoff \(\phi_{\max}\)
\end{minipage} & \begin{minipage}[b]{\linewidth}\raggedright
\(d_2 \pm \sigma_{\rm stat}\)
\end{minipage} & \begin{minipage}[b]{\linewidth}\raggedright
\(\chi^2 / \mathrm{dof}\)
\end{minipage} & \begin{minipage}[b]{\linewidth}\raggedright
\(p\)
\end{minipage} & \begin{minipage}[b]{\linewidth}\raggedright
Model weight
\end{minipage} \\
\midrule\noalign{}
1 & 0.10 & 1.3230 \(\pm\) 0.0815 & 41.58 / 51 & 0.824 & \(< 10^{-4}\) \\
2 & 0.10 & 1.2012 \(\pm\) 0.1803 & 41.00 / 50 & 0.814 & \(< 10^{-4}\) \\
3 & 0.10 & 1.3565 \(\pm\) 0.3360 & 40.71 / 49 & 0.794 & \(< 10^{-4}\) \\
1 & 0.15 & 1.2881 \(\pm\) 0.0430 & 48.85 / 63 & 0.905 & 0.0001 \\
2 & 0.15 & 1.2727 \(\pm\) 0.0995 & 48.82 / 62 & 0.889 & \(< 10^{-4}\) \\
3 & 0.15 & 1.2856 \(\pm\) 0.1622 & 48.81 / 61 & 0.870 & \(< 10^{-4}\) \\
1 & 0.20 & 1.3518 \(\pm\) 0.0297 & 70.93 / 75 & 0.612 & 0.0002 \\
2 & 0.20 & 1.2379 \(\pm\) 0.0569 & 65.82 / 74 & 0.740 & 0.0014 \\
3 & 0.20 & 1.1731 \(\pm\) 0.0909 & 65.00 / 73 & 0.737 & 0.0008 \\
1 & 0.25 & 1.4130 \(\pm\) 0.0217 & 118.55 / 87 & 0.014 &
\(< 10^{-4}\) \\
2 & 0.25 & 1.1930 \(\pm\) 0.0397 & 77.33 / 86 & 0.737 & 0.7286 \\
3 & 0.25 & 1.1897 \(\pm\) 0.0604 & 77.32 / 85 & 0.711 & 0.2688 \\
\bottomrule\noalign{}
\end{tabular}\end{table}

\subsection{S2.3 Uncertainty and agreement
criterion}\label{s2.3-uncertainty-and-agreement-criterion}

For the model average \(d_2=1.1922\), we weighted the within-model
variances and computed the weighted spread of the intercepts. The
protocol specified four tail variants and three step variants of the
highest-weight fit (Table S3). For each group we took the largest
absolute shift among these variants with \(p\ge0.01\). The inverse-time
tail was a prespecified diagnostic outside both groups. Combining the
four contributions in quadrature gives \(\sigma_{\rm tot}=0.0764\). The
sensitivity terms preclude interpreting this budget as a Gaussian
confidence interval.

The comparison used the prespecified reference 1.2296, independent of
the numerical refinement in Table I. A decision required
\(\sigma_{\rm tot}\le0.13\). Offsets up to \(2\sigma_{\rm tot}\)
indicated agreement and offsets above \(3\sigma_{\rm tot}\) indicated
disagreement. Intermediate results were inconclusive. The measured
offset was \(-0.0374\), or \(-0.49\sigma_{\rm tot}\). The distance to
the prespecified interval was 0.0368, below the separate threshold of
\(3\sigma_{\rm tot}\). The entire numerical interval in Table I lies
within \(0.50\sigma_{\rm tot}\) of the estimate.

\emph{Logarithmic terms.} Table S3 tests \(\phi^3\ln\phi\) in the
diffusivity. Adding \(c\ln\phi\) to the full-range quadratic in Eq.
(S22) gave \(c=0.027\pm0.074\) (statistical) in a post hoc fit. A
nonzero \(c\) would preclude a finite intercept. The data cannot exclude
a \(\phi^2\ln\phi\) term or establish P2.

\begin{table}[!htbp]\centering\small\setlength{\tabcolsep}{4pt}
\caption{Uncertainty budget and diagnostics. Only the primary estimate
includes systematic uncertainties. Parentheses in the third column give
nominal \(p\) values. \newline\textbf{Alt text.} Step dependence gives the
largest prespecified shift. The separate inverse-time diagnostic gives a
larger shift.}
\begin{tabular}{@{}
  >{\raggedright\arraybackslash}p{(\linewidth - 6\tabcolsep) * \real{0.2500}}
  >{\raggedright\arraybackslash}p{(\linewidth - 6\tabcolsep) * \real{0.2500}}
  >{\raggedright\arraybackslash}p{(\linewidth - 6\tabcolsep) * \real{0.2500}}
  >{\raggedright\arraybackslash}p{(\linewidth - 6\tabcolsep) * \real{0.2500}}@{}}
\toprule\noalign{}
\begin{minipage}[b]{\linewidth}\raggedright
Model or variant
\end{minipage} & \begin{minipage}[b]{\linewidth}\raggedright
\(d_2 \pm \sigma\)
\end{minipage} & \begin{minipage}[b]{\linewidth}\raggedright
\(\chi^2 / \mathrm{dof}\) (\(p\))
\end{minipage} & \begin{minipage}[b]{\linewidth}\raggedright
Role or shift
\end{minipage} \\
\midrule\noalign{}
Prospective average & 1.1922 \(\pm\) 0.0764 & - & Stat 0.0463, spread
0.0037, tail 0.0276, step 0.0540 \\
Reference (\(k=2\), cutoff 0.25) & 1.1930 \(\pm\) 0.0397 & 77.33 / 86
(0.737) & Reference fit \\
Tail windows 16--64 & 1.2207 \(\pm\) 0.0532 & (0.887) & Tail
(\(+0.0276\), sets \(\sigma_{\rm tail}\)) \\
Tail amplitude \(B(\phi)\) linear in \(\phi\) & 1.1870 \(\pm\) 0.0315 &
(0.760) & Tail (\(-0.0060\)) \\
One \(B\) per \(\phi\) across all steps & 1.1895 \(\pm\) 0.0400 &
(0.727) & Tail (\(-0.0036\)) \\
Added \(t^{-5/2}\) tail correction & 1.1965 \(\pm\) 0.0397 & (0.774) &
Tail (\(+0.0035\)) \\
Added \(\Delta t^2\) step term & 1.1944 \(\pm\) 0.0407 & (0.711) & Step
(\(+0.0014\)) \\
Constant three-body step slope (\(b_1=0\)) & 1.2059 \(\pm\) 0.0370 &
(0.740) & Step (\(+0.0128\)) \\
Added \(b_2\phi^2\Delta t\) step term & 1.2470 \(\pm\) 0.0524 & (0.776)
& Step (\(+0.0540\), sets \(\sigma_{\rm step}\)) \\
Free pair terms (single fit) & 1.1816 \(\pm\) 0.0697 & 75.00 / 86
(0.796) & Diagnostic \\
Pair terms set to zero (\(\eta = a_{\Delta t} = 0\)) & 1.1847 \(\pm\)
0.0334 & 76.94 / 88 (0.794) & Diagnostic \\
Added \(\phi\ln\phi\) in \(z_0\) (\(\phi^3\ln\phi\) in \(D_L^s\)) &
1.1667 \(\pm\) 0.1037 & 77.24 / 85 (0.713) & Diagnostic \\
Inverse-time tail (\(t^{-1}\)) & 1.2573 \(\pm\) 0.0445 & 106.47 / 86
(0.067) & Diagnostic \\
\bottomrule\noalign{}
\end{tabular}\end{table}

\emph{Post hoc sensitivity to extrapolation.} For the full-range
quadratic fit, the inverse-time tail raises the intercept by 0.0643 and
increases \(\chi^2\) from 77.33 to 106.47 at fixed parameter count.
Keeping the \(t^{-3/2}\) tail and restricting the quadratic fit to
\(\phi\le0.15\) raises it by 0.0797. Replacing the tail allowance by the
first shift gives a combined scale of 0.096. Replacing the model spread
by the second gives 0.110. Replacing both gives 0.125. Changing the tail
and concentration range simultaneously in one fit gives
\(1.379\pm0.114\) (statistical). The scale 0.125 therefore does not
bound the shift under combined changes. The fits share data and the
shifts include sampling noise. These comparisons illustrate sensitivity
outside the weighting rule and leave the prospective decision unchanged.

\emph{Post hoc sensitivity to calibration.} We repeated all 12 fits and
seven variants with both pair parameters free, retaining the discrete
pair response and all steps. The model average was \(1.2095\pm0.1779\).
The statistical, model, tail and step contributions were 0.1164, 0.0431,
0.1081 and 0.0676. Allowing one tail amplitude per concentration gave
the largest tail shift. Without the prior the combined uncertainty
exceeds 0.13. The single-fit diagnostic in Table S3 measures only
statistical uncertainty.

\FloatBarrier

\subsection{S2.4 Diagnostics and finite
size}\label{s2.4-diagnostics-and-finite-size}

At \(\Delta t=0.008\) we tested the four-window differences jointly
(Table S4). The reported differences are window means. Under
\(Y_N=Y_\infty+c/N\), the difference \(Y_{N/8}-Y_N\) equals \(7c/N\). We
divide \(|\overline{\Delta Y}|+2\,{\rm SE}\) by 7. The prespecified
divisor of 8 would give a smaller estimate. The joint tests use the
unscaled differences. The estimates apply to the tested window means and
give no direct bound on the dilute intercept or on the lowest fraction,
0.03. They were separate checks outside the uncertainty budget.

The split-half and size tests use covariances without the inflation
factor. The prespecified split-half test gives \(z=1.69\). Accounting
for the calibration shared by the two halves gives \(z=1.88\) in a post
hoc check.

\begin{table}[!htbp]\centering\small\setlength{\tabcolsep}{4pt}
\caption{Diagnostics for the 96 main runs and two size controls. The
controls enter only the size comparisons. The finite-size \(p\) values
use the full four-window covariance. \newline\textbf{Alt text.} The two size
controls give shifts of opposite signs. All thresholded checks
passed.}
\begin{tabular}{@{}
  >{\raggedright\arraybackslash}p{(\linewidth - 6\tabcolsep) * \real{0.2500}}
  >{\raggedright\arraybackslash}p{(\linewidth - 6\tabcolsep) * \real{0.2500}}
  >{\raggedright\arraybackslash}p{(\linewidth - 6\tabcolsep) * \real{0.2500}}
  >{\raggedright\arraybackslash}p{(\linewidth - 6\tabcolsep) * \real{0.2500}}@{}}
\toprule\noalign{}
\begin{minipage}[b]{\linewidth}\raggedright
Check
\end{minipage} & \begin{minipage}[b]{\linewidth}\raggedright
Measured result
\end{minipage} & \begin{minipage}[b]{\linewidth}\raggedright
Criterion
\end{minipage} & \begin{minipage}[b]{\linewidth}\raggedright
Outcome
\end{minipage} \\
\midrule\noalign{}
Equilibration (chunk 1 vs rest) & \(z \in [-1.79, -0.63]\) across 4 tail
windows & \(|z| \le 3\) & met \\
Finite size (\(\phi = 0.04\), \(N = 12\,500\) vs \(10^5\)) &
\(\Delta Y = 0.052 \pm 0.158\), \(p = 0.747\), large-system estimate
0.05275 & \(p \ge 0.01\) & met \\
Finite size (\(\phi = 0.15\), \(N = 12\,500\) vs \(10^5\)) &
\(\Delta Y = -0.043 \pm 0.021\), \(p = 0.128\), large-system estimate
0.01211 & \(p \ge 0.01\) & met \\
Split-half (rounds 0+2 vs 1+3) & \(1.2478 \pm 0.0477\) vs
\(1.1330 \pm 0.0484\), \(z = +1.69\) & \(|z| \le 3\) & met \\
Inter-run variance ratio (24 cells) & Mean 0.839 & Reported &
descriptive \\
Three-body step coefficients (best model) & \(b_0 = 3.30 \pm 2.99\),
\(b_1 = -11.8 \pm 13.0\) & Reported & descriptive \\
\bottomrule\noalign{}
\end{tabular}\end{table}

\FloatBarrier

\section{S3. Estimating dilute curvature from finite
concentrations}\label{s3.-estimating-dilute-curvature-from-finite-concentrations}

Simulations of 2000 spheres covered six fractions from 0.05 to 0.30 in
steps of 0.05. At each time step (0.001, 0.002 and 0.004), we subtracted
the pair response and fitted a constant plus a free \(t^{-3/2}\) tail at
lags 8, 16, 32 and 64 with their full covariance. We restored the
limiting pair contribution and extrapolated to zero step. The
concentration fits fixed the first two terms at \(1-2\phi\). The step
and concentration fits used diagonal inverse-variance weights.

With linear step extrapolation, the prespecified cubic fit gave
\(d_2=1.489\pm0.032\) and described the data poorly (\(\chi^2=15.6\) for
four degrees of freedom). A quartic fit gave \(1.175\pm0.091\)
(\(\chi^2=1.95\) for three). Quadratic extrapolation interpolates the
three steps exactly. With this choice the cubic and quartic estimates
were \(1.44\pm0.09\) and \(0.76\pm0.25\). The statistical errors
condition on the chosen forms. The curvature inferred from the quartic
fit is particularly sensitive to step extrapolation.

At \(\phi=0.20\) and 0.30, linear step extrapolation gives diffusivities
of 0.6453 and 0.4818. The cubic fit of Riest et al.~{[}S1{]} gives
0.6353 and 0.4618. Cichocki and Hinsen {[}S2{]} report 0.64 and 0.48 to
two decimal places (Table II). Moriguchi {[}S3{]} reports values at a
fixed finite step.

\clearpage

\section{S4. Sensitivity to the long-time
amplitude}\label{s4.-sensitivity-to-the-long-time-amplitude}

The dilute pair response to a force proportional to \(e^{st}\) has
contact ratio \((1+2k)/(1+2k+2k^2)\) with \(k=\sqrt{s/2}\). Its leading
long-time contribution to the diffusivity is
\(\sqrt{2/\pi}\,\phi\,t^{-3/2}\). To test whether the observed lags
reach the asymptotic regime, we compared the amplitude in Eq. (S22) with
a mode-coupling estimate. In units of \(D_0\) let \(D=D_L^s/D_0\) and
\(D_c=1/S(0)\), using the Carnahan--Starling compressibility
\(S(0)=(1-\phi)^4/[(1+2\phi)^2+\phi^3(\phi-4)]\) {[}S1{]}. Integrating
the negative velocity tail in Eq. (42) of van Beijeren {[}S4{]} in three
dimensions gives \(D(t)-D\simeq A t^{-3/2}\) in these units. We use the
corrected definitions following Eq. (41) {[}S5{]}. With
\(n=3\phi/(4\pi)\) the estimate and the corresponding amplitude after
pair subtraction are
\[A=\frac{nS(0)}{24\pi^{3/2}(D_c+D)^{5/2}}\left(\frac{D_c-D}{n}-\frac{dD}{dn}\right)^2,\qquad B_{\rm mc}(\phi)=\frac{A-\sqrt{2/\pi}\,\phi}{\phi^2}.\tag{S23}\]
The subtraction removes the leading dilute tail already included in the
pair response.

In a post hoc check we evaluated \(D\) and its derivative from the
full-range quadratic fit to \(z_0\) using all windows. We then replaced
the fitted polynomial multiplying \(h_w\) in Eq. (S22) by
\(B_{\rm mc}(\phi)\) and refitted the other parameters. With all four
windows the fit gave \(d_2=1.284\pm0.030\) and \(\chi^2=136.6\) for 89
nominal degrees of freedom. For \(t_w\ge16\) it gave \(1.229\pm0.035\)
and \(\chi^2=49.8\) for 65. These statistical errors condition on the
estimated amplitude. The fits reuse the same observations. The poor fit
with all windows cautions against imposing the asymptotic amplitude at
the earliest lag. The primary fit allows the amplitude to vary.

\FloatBarrier\section{Supplementary references}\label{supplementary-references}

{[}S1{]} J. Riest, T. Eckert, W. Richtering, and G. Nägele, ``Dynamics
of suspensions of hydrodynamically structured particles: analytic theory
and applications to experiments,'' Soft Matter 11, 2821--2843 (2015),
arXiv:1501.02696. \href{https://doi.org/10.1039/C4SM02816C}{\mbox{DOI\,10.1039/C4SM02816C}}.

{[}S2{]} B. Cichocki and K. Hinsen, ``Dynamic computer simulation of
concentrated hard sphere suspensions: II. Re-analysis of mean square
displacement data,'' Physica A 187, 133--144 (1992).
\href{https://doi.org/10.1016/0378-4371(92)90414-L}{\mbox{DOI\,10.1016/0378-4371(92)90414-L}}.

{[}S3{]} I. Moriguchi, ``Self-diffusion coefficient in dense hard sphere
colloids,'' J. Chem. Phys. 106, 8624--8625 (1997).
\href{https://doi.org/10.1063/1.473921}{\mbox{DOI\,10.1063/1.473921}}.

{[}S4{]} H. van Beijeren, ``Mode-coupling theory for purely diffusive
systems,'' J. Stat. Phys. 35, 399--412 (1984).
\href{https://doi.org/10.1007/BF01014393}{\mbox{DOI\,10.1007/BF01014393}}.

{[}S5{]} H. van Beijeren, Erratum to ``Mode-coupling theory for purely
diffusive systems,'' J. Stat. Phys. 39, 449--450 (1985).
\href{https://doi.org/10.1007/BF01018674}{\mbox{DOI\,10.1007/BF01018674}}.